\documentclass[journal,letterpaper]{IEEEtran}
\usepackage{amsmath,amssymb,graphicx,booktabs,url}
\usepackage[font=small]{caption}
\begin{document}

\title{Agent Traffic as a 6G Workload: A Two-Level Empirical Characterization from Real Platform Telemetry}

\author{Ruijie Li}

\maketitle

\begin{abstract}
The defining workload of 6G is expected to be machine-native intelligence rather than human-driven data transfer, yet no study has \emph{measured} the arrival process a deployed autonomous agent generates on a real radio link. This letter contributes the first empirical characterization of real agent traffic from a deployed platform over a real cellular link (extending prior controlled testbed measurements to a live wireless edge client), observed via application-layer telemetry, which captures the coupled generation--transmission process without packet capture. We propose a two-level framework---within-task (Level~1) versus cross-task pooled (Level~2)---and show that the pooled heavy tail is quantitatively explained by log-variance additivity, dominated by within-task log-variance ($\sim 83\%$) with a smaller cross-task heterogeneity contribution ($\sim 17\%$). Maximum-likelihood fitting with KS and AIC selects log-normal inter-arrival times and decisively rejects Poisson ($p=7.9\times10^{-123}$). The findings yield quantitative, p99-based uplink capacity-planning rules for 6G edge clients.
\end{abstract}


\section{Introduction}
\label{sec:intro}

The defining workload of 6G is expected to be machine-native intelligence rather than human-driven data transfer. Surveys frame 6G as ``native intelligence'' in which generative-AI (GenAI) functions are woven into the radio and core fabric \cite{celik}, \cite{sheraz}, and early work already couples autonomous agents with wireless systems \cite{yang}. At the same time, the agent ecosystem is becoming a \emph{protocolized} network of its own: open coordination standards such as A2A and MCP now let heterogeneous agents discover, invoke, and hand off context to one another \cite{a2a}, \cite{mcp}.

Yet none of this literature has \emph{measured} real agent traffic \emph{as a wireless edge client experiences it}. Architecture, semantics, and protocol designs are discussed; the arrival process an agent generates on a radio link is not characterized. The gap matters because an agent does not issue one request and stop---it runs a closed control loop in which every step is a round trip: the agent sends a request over the cellular \emph{uplink}, the model generates tokens on the server, the tokens stream back over the \emph{downlink}, and the agent acts and requests again. The delay the agent observes is therefore the \emph{coupled} sum of server-side generation and wireless transmission: the arrival of generated tokens at the client is gated by both the model's generation rate and the radio's throughput and latency. Classical traffic theory was built for human-driven web---Poisson arrivals, short flows, download-dominant asymmetry \cite{leland}--\cite{paxson}---while agents violate all three by construction and do so over the very radio a 6G base station must schedule. Two recent studies point at the gap but do not close it from the wireless edge: Cisco's 2026 report finds agent traffic growing $+450\%$ versus human traffic and $9\%$ of AI flows uplink-dominant versus $0.5\%$ for web \cite{cisco}, while Lamagna~\emph{et~al.}\ show log-normal inter-arrivals and rejected Poisson across coordination topologies in a \emph{controlled, repeated-run, wired} testbed (500 runs) \cite{lamagna}. Neither provides a \emph{decomposed} characterization that separates what happens \emph{inside} one task from what a base station sees when many tasks are \emph{pooled}, nor do they capture the generation--transmission coupling a wireless client sees.

This letter contributes: (1) the \textbf{first empirical characterization of real agent traffic from a deployed platform over a real cellular link (extending prior controlled testbed measurements to a live wireless edge client)}, measured at a wireless edge client via application-layer telemetry, which captures the coupled generation--transmission process without packet capture, so that generation and transmission delays are observed \emph{coupled} exactly as they would be at a 6G user plane; (2) a \textbf{two-level framework}---within-task (Level~1) versus cross-task pooled (Level~2)---showing that the pooled heavy tail is quantitatively explained by log-variance additivity, dominated by within-task log-variance ($\sim 83\%$) with a smaller cross-task heterogeneity contribution ($\sim 17\%$); and (3) \textbf{quantitative, p99-based uplink capacity-planning rules} for 6G edge clients. Token-level usage breakdowns such as \cite{salim} and agent-web abstractions such as \cite{chen} motivate the workload, but our contribution is the measured arrival and size process itself.

\section{Measurement Methodology and Dataset}
\label{sec:method}

\textbf{Access path.} The agent runs on a PC, but its only path to the LLM backend is a real 5G cellular link, so the agent--model interaction ran as a closed loop over that 5G uplink/downlink: each step sends a request upstream, the model generates tokens that stream back on the downlink, and the next step follows. Agent traffic therefore traversed a real 5G link whose volume and burst structure are what a 5G/6G base station would observe at the application-plus-transport boundary; crucially, because the client is on this 5G link, the \emph{generation} delay and the \emph{wireless transmission} delay are coupled on the same radio bottleneck---exactly the AI-native user-plane scenario 6G must plan for. We observe it at the source via platform telemetry.

\textbf{Application-layer telemetry.} We use the WorkBuddy agent platform's OpenTelemetry-style execution traces (spans). Each span records \texttt{startedAt}, \texttt{duration}, parent/child links, a type (\texttt{generation}, \texttt{tool}, or \texttt{orchestration}), and a task-level token total. This is \emph{richer} than packets---it exposes semantic structure (which call triggered which)---and is transport-agnostic.

\textbf{Metric mapping.} We read the WorkBuddy telemetry and interpret each span as a concrete physical event on the 5G link:
\begin{itemize}
\item \emph{Arrival time} of an LLM call = the instant the agent issues that call (the demand for a model response); the sequence of these instants defines the arrival process.
\item \emph{Transfer delay} of one call = the end-to-end agent--model round trip it experiences: uplink request transmission + server-side generation + downlink token-stream transmission. Because the client sits on the 5G link, generation and transmission are observed \emph{coupled}, not separately.
\item \emph{Per-call packet size} of one call = its real payload in each direction: the uplink request (prompt) and the downlink response, measured as UTF-8 bytes. These are concentrated at a serialization mode of $\approx 124$ KB (not a hard cap); tokens map to bytes only roughly (English BPE $\approx 3.5$--$4$ bytes/token), so bytes are the physical-layer proxy and tokens the LLM-native unit; no statistical conclusion depends on the byte/token conversion. Reported payloads are UTF-8 application bytes; real radio resource use also includes TLS/HTTP/JSON framing overhead (a few KB to tens of KB), non-negligible against the $1.4$ KB median downlink, and should be added when converting to radio capacity.
\item \emph{Topology} of a task = how that single task is decomposed into multiple agents: the parent/child call tree plus the distinct agent names, capturing orchestrator--star versus multi-agent structure.
\end{itemize}

\textbf{Dataset.} Extraction on 2026-09-04 from \texttt{\textasciitilde/.workbuddy} yields $N = 631$ agent tasks (workflows) comprising $20{,}128$ spans. Of these, $437$ tasks contain $\geq 2$ LLM (\texttt{generation}) calls and are used for the two-level analysis; $81$ ``large'' tasks ($\geq 20$ calls) are used for stable within-task fitting. Total tokens consumed are $391{,}413{,}318$ ($\approx 3.9 \times 10^8$). Per-task tokens: p50 $= 190{,}578$, p90 $= 1{,}904{,}341$, p95 $= 2{,}525{,}796$, p99 $= 4{,}806{,}905$. LLM calls per task: p50 $= 3$, p90 $= 20$, p95 $= 27$, p99 $= 43$. Spans per task: p50 $= 15$, p90 $= 87$, p95 $= 116$, p99 $= 199$. Size and inter-arrival statistics use the $5{,}305$ generation (LLM) spans drawn from the same $631$-task set, while end-to-end latency statistics use all $20{,}128$ spans.

\section{Two-Level Traffic Model}
\label{sec:model}

We model the inter-LLM-call inter-arrival time (IAT) at two nested levels.

\textbf{Level 1 (within-task).} Inside task $i$, the $K_i$ successive generation calls produce IATs whose log is approximately normal:
\begin{equation}
Y_{ij} = \ln(\text{IAT}_{ij}) \sim \mathcal{N}(\mu_i,\, \sigma_{\text{within}}^2),\qquad j=1,\dots,K_i-1.
\end{equation}
Level-1 IAT is the gap between successive sorted generation-call start times and is well defined for serially issued calls; under the observed p99 fan-out of $156$ (Section~\ref{sec:results}) bursts of concurrent calls can yield near-zero gaps, so we restrict the within-task fit to serial segments and treat concurrent sub-calls as a marked process, not a 1-D arrival stream.
Equivalently, $\text{IAT}_{ij} \sim \text{log-normal}(\mu_i,\, \sigma_{\text{within}}^2)$, with density
\begin{equation}
f(x)=\frac{1}{x\,s\sqrt{2\pi}}\,\exp\!\left(-\frac{(\ln x-\mu)^2}{2s^2}\right),\qquad x>0.
\end{equation}
Here CV is the coefficient of variation (standard deviation divided by mean) and $s=\sigma$ is the log-normal shape parameter (the standard deviation of $\ln\text{IAT}$). The log-normal coefficient of variation is
\begin{equation}
\text{CV} = \sqrt{\exp(s^2)-1}\quad\Longleftrightarrow\quad s = \sqrt{\ln(1+\text{CV}^2)}.
\end{equation}

\textbf{Level 2 (pooled).} Pooling all tasks concatenates their IAT sequences. The per-task means $\mu_i$ are themselves heterogeneous across tasks, with variance $\sigma_{\text{cross}}^2$.

\textbf{Log-variance additivity (theoretical anchor).} Applying the law of total variance to $Y=\ln(\text{IAT})$,
\begin{equation}
\underbrace{\operatorname{Var}(Y)}_{\text{pooled }s_{\text{pool}}^2}
   = \underbrace{\mathbb{E}_i[\operatorname{Var}(Y\mid i)]}_{\sigma_{\text{within}}^2}
   + \underbrace{\operatorname{Var}_i(\mathbb{E}[Y\mid i])}_{\sigma_{\text{cross}}^2}.
\end{equation}
Thus $s_{\text{pool}}^2 = \sigma_{\text{within}}^2 + \sigma_{\text{cross}}^2$. This identity is why Level~2 is necessarily heavier-tailed than Level~1: the pooled log-variance is the \emph{sum} of within-task log-variance and cross-task heterogeneity log-variance. The decomposition is the agent analogue of the classical rejection of Poisson and the ``log-normal rule of thumb'' established for Internet traffic \cite{leland}--\cite{paxson}; we adopt log-normal/Poisson-rejection exactly because those foundational studies showed human web traffic already fails Poisson, and agents intensify the same mechanism.

\textbf{Coupled up/down pair and the packet-size companion.} A generation call is not a unidirectional packet: it is a tightly coupled request--response episode in which the client transmits the prompt on the \emph{uplink}, the server generates, and the completion streams back on the \emph{downlink}. The two directions are driven by the same event and are statistically dependent, so uplink and downlink must be modeled \emph{jointly}, not as independent flows. Classic traffic characterization pairs an \emph{arrival process} (the IATs above) with a \emph{packet-size process}; we therefore complement the IAT model with a per-call size process covering both directions, derived from the real per-call payloads in Section~\ref{sec:method}.

\section{Empirical Characterization}
\label{sec:results}

\begin{figure}[!t]
\centering
\includegraphics[width=\columnwidth]{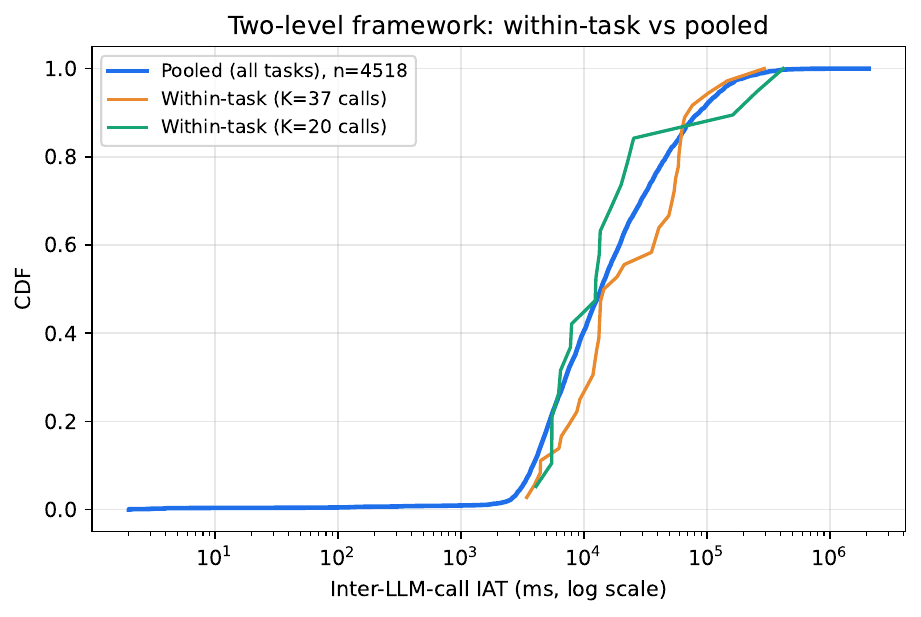}
\caption{Within-task (Level 1) versus pooled (Level 2) IAT: within-task is more regular (mean CV 1.304 vs 1.974) yet both are log-normal, Poisson rejected at both levels.}
\label{fig:within}
\end{figure}

\textbf{Level 1---within-task is log-normal and more regular, Poisson still rejected.} Over the $81$ large tasks, the mean within-task CV is $1.304$, lower than the pooled $1.974$---confirming Level~1 is more regular. Best-fit counts: log-normal $64$, Weibull $10$, exponential $7$ (of $81$); i.e. $64/81 = 79\%$ best-fit log-normal. Poisson is rejected for the large majority of within-task fits (the remaining $7/81$ still best-fit exponential). Fig.~\ref{fig:within} contrasts the within-task and pooled distributions directly.

\begin{figure}[!t]
\centering
\includegraphics[width=\columnwidth]{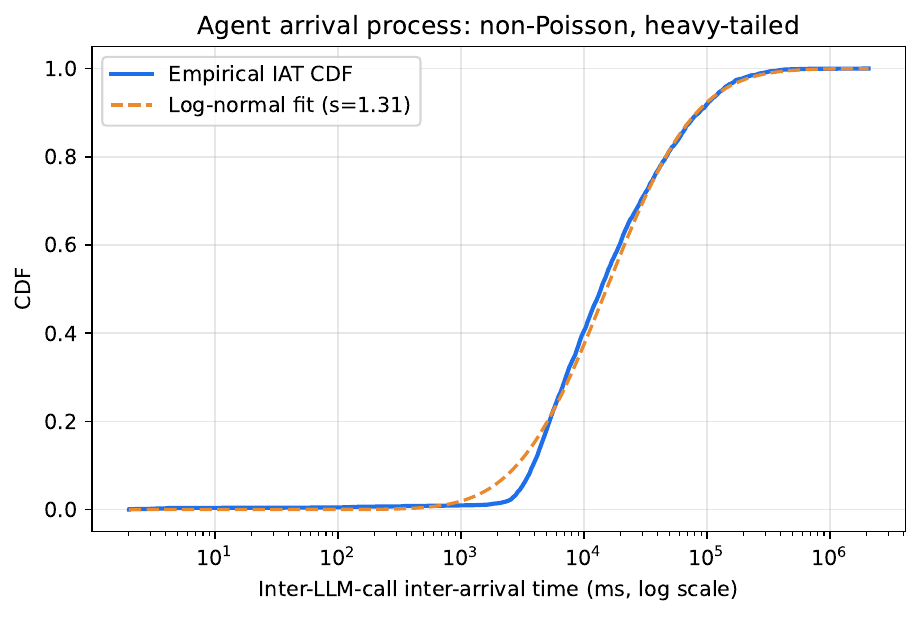}
\caption{Pooled inter-LLM-call IAT (Level 2): empirical CDF versus the selected log-normal fit ($s=1.315$, scale$=15{,}319$; KS $p=2.7\times10^{-17}$ against the fit) and the decisively rejected exponential null (KS $p=7.9\times10^{-123}$).}
\label{fig:iat}
\end{figure}

\textbf{Level 2---pooled IAT is log-normal, Poisson decisively rejected.} The pooled inter-LLM-call IAT over all generation spans has p50 $= 13{,}745$ ms (13.7 s), p90 $= 86{,}518$ ms, p95 $= 132{,}557$ ms, p99 $= 287{,}972$ ms (288 s), and coefficient of variation CV $= 1.974$ (CV $=$ standard deviation $/$ mean). Maximum-likelihood estimation (MLE), scored by the Kolmogorov--Smirnov (KS) goodness-of-fit test and the Akaike information criterion (AIC), selects \textbf{log-normal} with shape $s = 1.315$ (the standard deviation of $\ln\text{IAT}$) and scale $= 15{,}319$ (the log-normal median, $\exp(\mu)$): AIC $\,102{,}377 <$ Weibull $\,102{,}824 <$ exponential $\,103{,}437$; against the fitted log-normal the KS distance is $0.066$ (KS $p = 2.7\times10^{-17}$), so log-normal is the best of the three families by AIC yet not an exact point fit at $N = 5{,}305$, while the exponential (Poisson-null) KS $p$-value is $7.9 \times 10^{-123}$, \textbf{decisively rejected}. Fig.~\ref{fig:iat} plots the pooled CDF against the log-normal fit and the rejected exponential.

\begin{figure}[!t]
\centering
\includegraphics[width=\columnwidth]{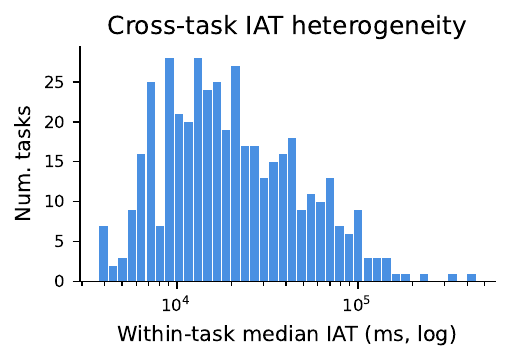}
\caption{Cross-task heterogeneity: distribution of per-task median IAT (log-normal, $s=0.869$, KS $p=0.11$). This \emph{IAT} heterogeneity is the cross-task component ($\sim 17\%$, K-weighted) of the Level-2 pooled tail, secondary to within-task log-variance ($\sim 83\%$).}
\label{fig:het}
\end{figure}

\begin{figure}[!t]
\centering
\includegraphics[width=\columnwidth]{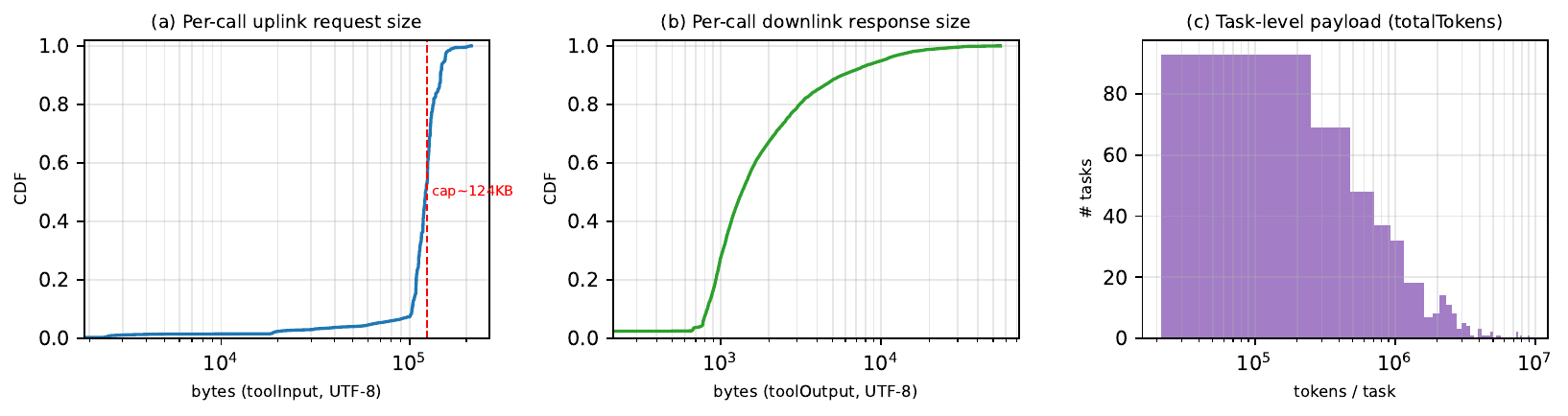}
\caption{Per-call packet size from real payloads. (a) Uplink request (prompt, \texttt{toolInput}) is large and tight (p50 $121$ KB; $47\%$ concentrate at the $\approx 124$ KB serialization mode); (b) downlink response (completion, \texttt{toolOutput}) is small and heavy-tailed (p50 $1.4$ KB). Median uplink/downlink $\approx 89\times$. (c) Task-level payload (\texttt{totalTokens}) for reference.}
\label{fig:size}
\end{figure}

\textbf{Cross-task heterogeneity---a secondary contribution to the pooled tail.} The Level-2 pooled tail combines within-task log-variance ($\sim 83\%$) with a secondary cross-task heterogeneity contribution ($\sim 17\%$, K-weighted); the cross-task part is heterogeneity in the \emph{per-task median} IAT, not packet size. The per-task median IAT is itself log-normal: p50 $= 17{,}956$ ms (18.0 s), p90 $= 69{,}069$ ms, p99 $= 149{,}176$ ms, best-fit log-normal $s = 0.869$ (KS $p = 0.11$, good fit). This cross-task IAT heterogeneity adds to the within-task log-variance via the law of total variance, producing the slightly heavier pooled tail (K-weighted split $1.431 + 0.298 = 1.729$). Per-task call count $K_i$ (over the $437$ multi-call tasks): p50 $= 7$, p90 $= 25$, p99 $= 52.6$. Task-level payload is shown separately in Fig.~\ref{fig:size}(c); it is \emph{not} the tail driver. Fig.~\ref{fig:het} shows the per-task median IAT distribution.

\begin{figure}[!t]
\centering
\includegraphics[width=\columnwidth]{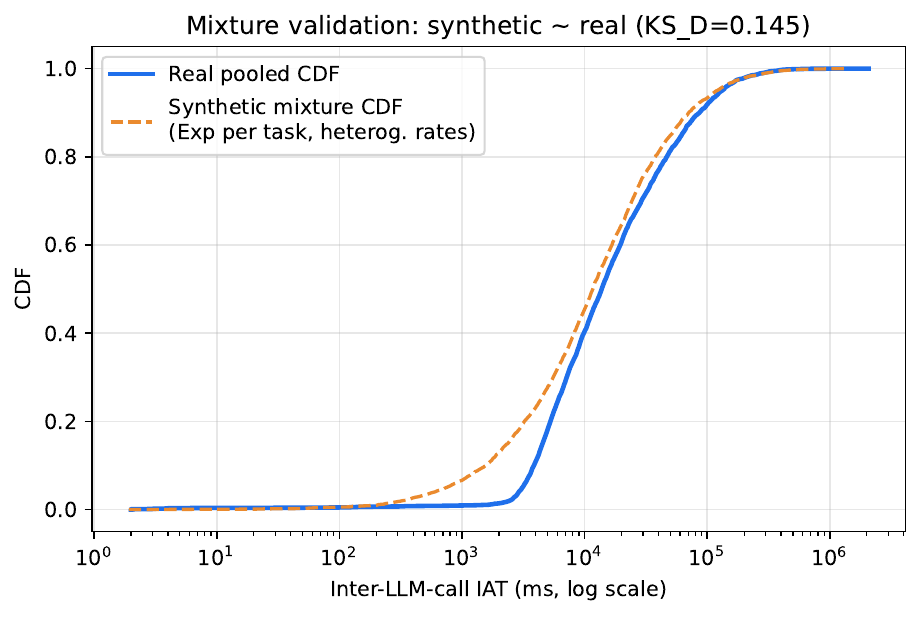}
\caption{Mixture validation: synthetic two-level mixture (per-task exponential mixed over tasks) matches the real pooled tail order but is not an exact fit (KS$_D=0.145$); median under-fit reflects the within-task log-normal, not exponential, structure, so it confirms the direction of the cross-task contribution, not a calibrated CDF.}
\label{fig:mix}
\end{figure}

\textbf{Mixture validation.} We test the two-level model by simulating a two-level mixture: per task $i$, draw IATs from $\text{Exp}(\hat{\lambda}_i)$ using the cross-task rate heterogeneity, then mix over tasks. The synthetic pooled IAT matches the real tail order but is not an exact fit (KS$_D = 0.145$, well above the N-level critical value): real p50 $= 13{,}745$ ms vs simulated $11{,}692$ ms (15\% low); real p99 $= 287{,}972$ ms vs simulated $303{,}712$ ms (5.5\% high). The simulated median under-fit reflects that real within-task arrivals are log-normal, not exponential; we read the mixture as confirming the direction of the cross-task contribution, not as a calibrated CDF generator. Fig.~\ref{fig:mix} compares real and synthetic CDFs.

\textbf{Log-variance additivity check.} We split the pooled log-variance by the law of total variance, weighting each task by its number of IATs $K_i$. Over the $437$ multi-call tasks the K-weighted decomposition is $\operatorname{Var}(Y)=1.729=\mathbb{E}[\operatorname{Var}(Y\mid i)]+\operatorname{Var}(\mathbb{E}[Y\mid i])=1.431+0.298$: the pooled variance is dominated by within-task log-variance ($\sim 83\%$) with a smaller cross-task heterogeneity contribution ($\sim 17\%$). The cross-task term is estimated from the per-task MEAN $\ln$ IAT ($\operatorname{Var}(\mathbb{E}[Y\mid i])=0.298$), not from per-task medians, which inflate it through median-sampling noise that is largest for small-$K$ tasks. The two-level decomposition therefore quantitatively accounts for the pooled tail.

\begin{figure}[!t]
\centering
\includegraphics[width=\columnwidth]{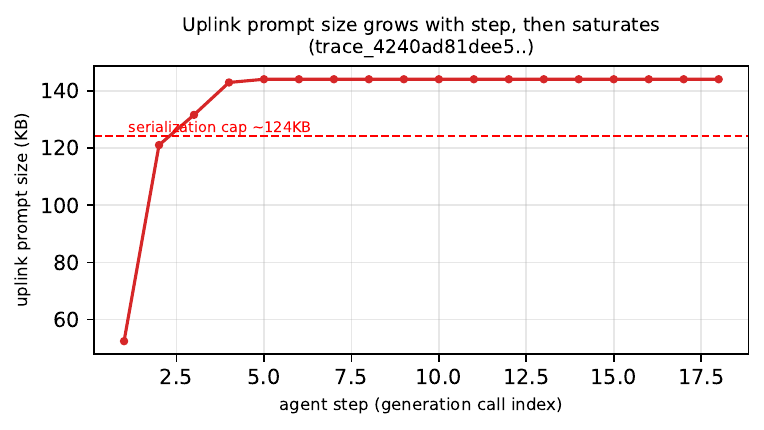}
\caption{Uplink prompt size versus agent step for a representative task: the prompt grows with accumulated context and then saturates the serialization cap. $352/631$ tasks show this saturation.}
\label{fig:growth}
\end{figure}

\textbf{Per-call packet size.} Using the UTF-8 byte length of each generation span's \texttt{toolInput} (uplink request) and \texttt{toolOutput} (downlink response) over $5{,}305$ generation spans, the uplink request is large and tight: p50 $= 121$ KB, p90 $= 146$ KB, p99 $= 168$ KB (CV $= 0.23$). A serialization mode at $\approx 124$ KB concentrates $47\%$ of calls (prompt growth pins at this value, Fig.~\ref{fig:growth}); the distribution is therefore a spike-and-tail, not a censored log-normal, and p90/p99 are raw empirical percentiles over the $5{,}305$ spans. The downlink response is an order of magnitude smaller and heavy-tailed: p50 $= 1.4$ KB, p90 $= 5.8$ KB, p99 $= 22$ KB (CV $= 1.5$). The median uplink/downlink ratio is $\approx 89\times$ (p90 $\approx 25\times$)---a near-inversion of the human-web pattern (small request, large download). Fig.~\ref{fig:size} shows the per-call distributions and, for reference, the task-level token payload (\texttt{totalTokens}) distribution. Bytes are the physical-layer proxy; tokens remain the LLM-native unit.

\textbf{Prompt growth within a task (why the uplink stays heavy).} Because every step re-includes prior context, the uplink prompt grows with the step index until it reaches the serialization cap. In $352/631$ tasks the prompt saturates the cap; a representative task rises $52 \to 121 \to 132 \to 144$ KB over its first steps and then pins at the cap (Fig.~\ref{fig:growth}). This is the mechanism behind the persistent uplink burden: the uplink carries a large, growing, context-laden prompt on \emph{every} call.

\begin{figure}[!t]
\centering
\includegraphics[width=\columnwidth]{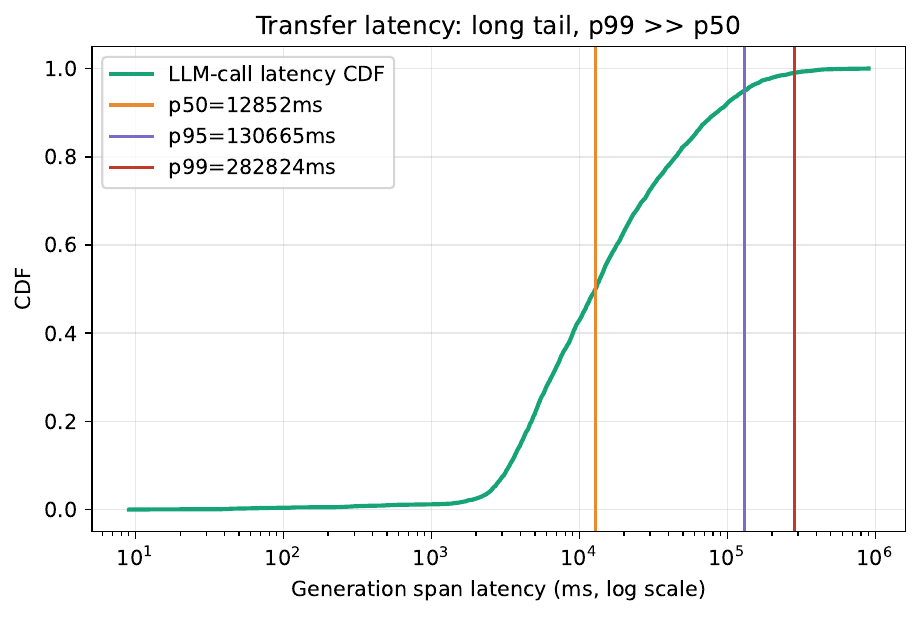}
\caption{Latency: single LLM generation call p50 $= 12{,}852$ ms, p99 $= 282{,}824$ ms; whole agent task p50 $= 145{,}139$ ms, p99 $= 1{,}708{,}058$ ms ($\approx 28$ min).}
\label{fig:lat}
\end{figure}

\textbf{Latency.} A single \texttt{generation} call: p50 $= 12{,}852$ ms (12.9 s), p95 $= 130{,}665$ ms, p99 $= 282{,}824$ ms (283 s). A whole agent task: p50 $= 145{,}139$ ms (145 s), p95 $= 973{,}260$ ms, p99 $= 1{,}708{,}058$ ms (1708 s $\approx 28$ min). Fig.~\ref{fig:lat} shows both.

\begin{figure}[!t]
\centering
\includegraphics[width=\columnwidth]{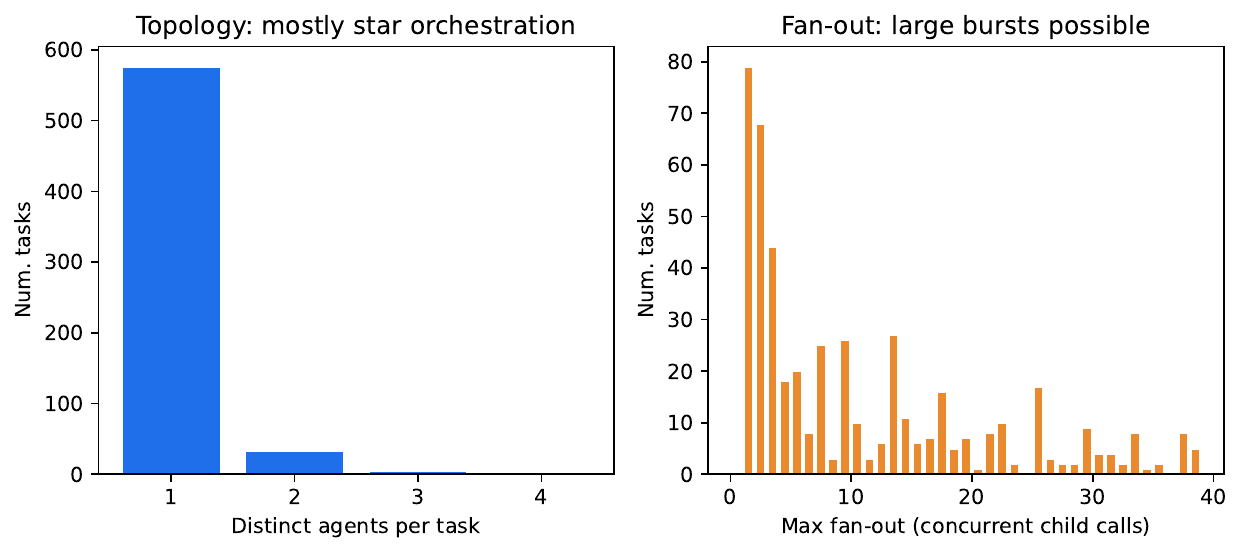}
\caption{Topology: orchestrator-star 593 tasks (94.0\%) vs multi-agent 38 (6.0\%).}
\label{fig:topo}
\end{figure}

\begin{figure}[!t]
\centering
\includegraphics[width=\columnwidth]{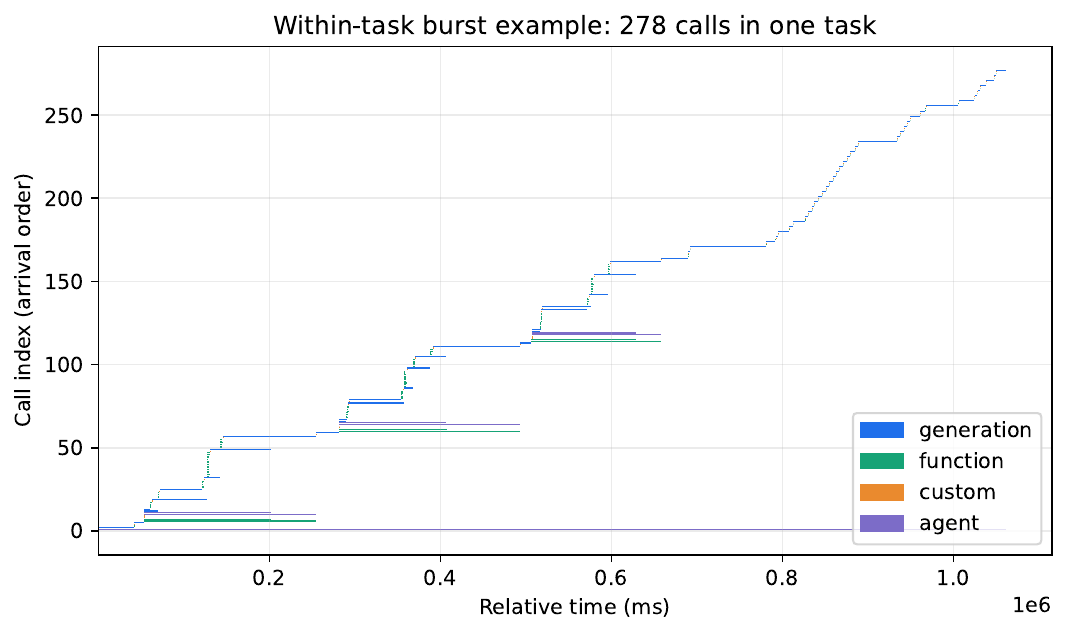}
\caption{Burst timeline: concurrent LLM calls over time for a representative multi-agent task, showing fan-out bursts up to p99 $= 156$.}
\label{fig:burst}
\end{figure}

\begin{figure}[!t]
\centering
\includegraphics[width=\columnwidth]{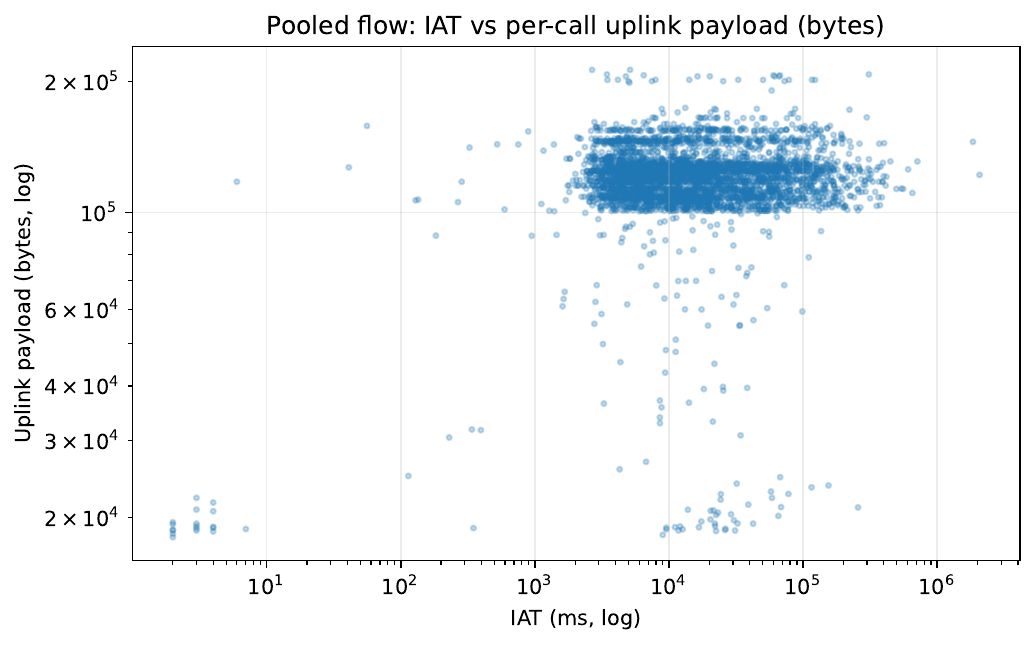}
\caption{Scatter of inter-arrival time versus per-call uplink payload size (bytes) for pooled generation calls, illustrating the lack of IAT--size correlation assumed by the two-level model.}
\label{fig:scatter}
\end{figure}

\textbf{Topology and burst.} Orchestrator-star topology covers $593$ tasks ($94.0\%$); multi-agent $38$ ($6.0\%$). Max fan-out (concurrent child calls of one parent): p50 $= 13$, p90 $= 80$, p95 $= 105$, p99 $= 156$; these bursts produce near-zero IAT gaps and are modeled as a marked process rather than a 1-D arrival stream (see Level~1). Fig.~\ref{fig:topo} shows the topology split; Fig.~\ref{fig:burst} shows a burst timeline of concurrent calls; Fig.~\ref{fig:scatter} is the IAT--size scatter.

\textbf{Representative within-task arrival sequence (Table~\ref{tab:sample}).} Task \texttt{trace\_75c18aca} issues $K \approx 29$ generation calls; the first ten calls and their inter-arrival gaps are shown. The IATs are highly variable even within one task (from $2{,}700$ ms to $40{,}641$ ms), illustrating the within-task log-normal arrival process that Level~1 models.

\begin{table}[!t]
\centering
\caption{Representative within-task arrival sequence: \texttt{trace\_75c18aca} ($K \approx 29$ generation calls; first ten shown). IAT is the gap to the previous call.}
\label{tab:sample}
\begin{tabular}{cccc}
\toprule
call \# & Relative arrival (ms) & IAT (ms) & Type \\
\midrule
1 & 0 & --- & generation \\
2 & 126,375 & 126,375 & generation \\
3 & 132,902 & 6,527 & generation \\
4 & 136,144 & 3,242 & generation \\
5 & 139,096 & 2,952 & generation \\
6 & 179,737 & 40,641 & generation \\
7 & 194,710 & 14,973 & generation \\
8 & 197,410 & 2,700 & generation \\
9 & 232,652 & 35,242 & generation \\
10 & 238,551 & 5,899 & generation \\
\bottomrule
\end{tabular}
\end{table}

\section{Implications for 6G}
\label{sec:impl}

We emphasize that all measurements are application/transport-layer telemetry from a single client over one 5G link; no RAN, PHY, scheduling, or NTN data were collected, so the following implications are planning heuristics, not validated radio-layer conclusions. Viewed through the two-level lens, four planning features follow directly from Section~\ref{sec:results}.

\textbf{F1---Non-Poisson heavy-tail IAT $\Rightarrow$ plan by p99, not Poisson mean.} With pooled CV $= 1.974$ and a decisively rejected exponential (Poisson) null, capacity must be sized on the p99 IAT ($287{,}972$ ms) and p99 task latency ($1{,}708{,}058$ ms), not the Poisson mean \cite{leland}, \cite{paxsonfloyd}. The within-task/pooled gap (Section~\ref{sec:model}) means slicing should provision for \emph{pooled} statistics, not per-task regularity.

\textbf{F2---Uplink-dominant traffic (measured per call) $\Rightarrow$ size the uplink, not the downlink.} Real per-call payloads show the uplink request (median $121$ KB) is $\approx 89\times$ the downlink response (median $1.4$ KB), inverting the human-web downlink-dominant pattern. This is structural: every LLM call re-sends the system prompt plus accumulated context, so the uplink carries a large, growing payload on every step (Figs.~\ref{fig:size}--\ref{fig:growth}). The finding is consistent with Cisco's $9\%$ of AI flows being uplink-dominant versus $0.5\%$ for web \cite{cisco}, and it contradicts the download-biased assumptions of legacy traffic models \cite{paxson}. We stress this is an \emph{application/transport-layer} measurement of structural uplink load; direct RAN congestion (scheduling, HARQ, buffer occupancy) is out of scope, and quoted byte sizes exclude TLS/HTTP/JSON framing overhead.

\textbf{F3---Extreme concentration $\Rightarrow$ elastic, p99-sized edge clients.} Tokens per task span p50 $= 190{,}578$ to p99 $= 4{,}806{,}905$; the token distribution is extremely heavy-tailed (p99/p50 $\approx 25\times$), implying strong concentration in which a small fraction of giant tasks consume most of the $3.9 \times 10^8$ total tokens. Edge offload should be elastic and sized to p99 task tokens, not average \cite{salim}; extension to non-terrestrial backhaul is speculative and left to future work with NTN-specific measurements.

\textbf{F4---Long-tail latency + long-lived flows $\Rightarrow$ guaranteed low-variance end-to-end slice, not peak bandwidth.} Whole-task p99 $\approx 28$ min and flow durations far exceeding those of web \cite{cisco} call for a guaranteed low-variance end-to-end slice rather than peak-bandwidth provisioning, as flows persist for tens of minutes regardless of radio-layer jitter. Topology is mostly star (94.0\%) but fan-out p99 $= 156$ creates burst contention (Fig.~\ref{fig:burst}); long-lived sessions favor QUIC-style transport \cite{a2a}, \cite{cisco}.

\section{Conclusion}
\label{sec:concl}

We presented the first empirical characterization of real agent traffic from a deployed platform over a real cellular link (extending prior controlled testbed measurements to a live wireless edge client), observed via application-layer telemetry. A two-level model---within-task (Level~1) versus cross-task pooled (Level~2)---shows pooled inter-arrival times are log-normal with Poisson decisively rejected, and that the pooled heavy tail is quantitatively explained by log-variance additivity, with the pooled variance dominated by within-task log-variance ($\sim 83\%$) and a secondary cross-task heterogeneity contribution ($\sim 17\%$) (K-weighted split $1.431 + 0.298 = 1.729$). Real per-call payloads reveal a coupled, uplink-dominant request/response pair (median uplink $\approx 89\times$ downlink), inverting the human-web pattern. The findings yield p99-based uplink capacity rules for 6G edge clients.

Scope and limitations: measurements are from a single deployed platform over one 5G link via application/transport-layer telemetry, with no RAN/PHY data. Future work will increase task diversity, including coding agents and multimodal‑processing analyses.

\end{document}